\documentclass[groupedaddress,aps,pra,superscriptaddress,showpacs,twocolumn,prl]{revtex4}%
\usepackage{epsfig,dsfont,amssymb,amsmath,amsthm,amsfonts,amsbsy,mathrsfs} 
\usepackage{subcaption}
\usepackage{graphicx, color}
\usepackage{epstopdf}
\usepackage{mathdots}
\usepackage{float}
\usepackage{tikz}
\newcommand{\Tr}{\operatorname{Tr}}

\begin{document}

\title{Monogamy relations of entanglement measure vectors}

\author{Zhi-Xiang Jin}
\thanks{Corresponding author: jzxjinzhixiang@126.com}
\author{Wen-Hui Liu}
\affiliation{School of Computer Science and Technology, Dongguan University of Technology, Dongguan 523808, China}
\author{Bing Yu}
\thanks{Corresponding author: mathyu590@163.com}
\affiliation{School of Mathematics and Systems Science, Guangdong Polytechnic Normal University, Guangzhou,510665,China}
\author{Shao-Ming Fei}
\thanks{Corresponding author: feishm@cnu.edu.cn}
\affiliation{School of Mathematical Sciences, Capital Normal University, Beijing 100048, China}
\affiliation{Max-Planck-Institute for Mathematics in the Sciences, Leipzig 04103, Germany} \vspace{7pt}

\begin{abstract}
Monogamy of entanglement fundamentally restricts how quantum correlations can be distributed among multiple parties. However, standard scalar entanglement measures collapse the  spectral information of high-dimensional entanglement into a single number, rendering many essential features invisible. We develop a vectorized framework based on R$\acute{e}$nyi-$\alpha$ entanglement measures. We prove that the resulting entanglement-measure vector satisfies a generalized monogamy relation under vector majorization for any $n$-qubit states. We introduce the vector monogamy gap $\Delta \mathbf{E}_{\vec{\alpha}}$ and show that it serves as a spectral signature: for a $d$-dimensional GHZ-type state, $\Delta \mathbf{E}_{\vec{\alpha}}$ is parallel to the all-ones vector if and only if the state is maximally entangled. Any deviation from this parallelism unambiguously signals non-uniform local spectra, enabling the detection of adversarial or decohered states without full state tomography. We further extend the vector monogamy relation to quantum networks composed of EPR, GHZ and W states, establishing a rigorous criterion for network topology certification. Our work elevates entanglement monogamy from a scalar constraint to a multidimensional resource certificate, with direct applications in quantum networks and device-independent quantum cryptography.
\end{abstract}
\maketitle

\section{Introduction}
Quantum entanglement is not only a signature of nonlocal correlation but also the key resource in quantum communication and networks, including superdense coding \cite{bs}, teleportation \cite{bbc}, quantum cryptography \cite{MP}, and one-way quantum computing \cite{rh}. One of its most counterintuitive features is monogamy \cite{ckw,MK}: in a tripartite system $ABC$, the entanglement shared between $A$ and $BC$ limits $A$'s entanglement with $B$ and $C$ individually. For a scalar entanglement measure $\mathcal{E}$, this is captured by the inequality $\mathcal{E}(\rho_{A|BC}) \ge \mathcal{E}(\rho_{AB}) + \mathcal{E}(\rho_{AC})$, famously exemplified by the Coffman–Kundu–Wootters (CKW) inequality for concurrence. Similar monogamy relations have been established for powers of entanglement measures \cite{T.J.Osborne,Oliveira(2014),Bai3PRL,Guo,Fei1,Jin,ly,Bai(2014),Luo(2016),Sara(2016),R(2015),Khan(2019),Koashi(2004),Ou(2007),Luo2021,jinpra18,jinpra19,jinaqte,jinqip,gy1,gy2,gy3,kim1,zhu}, as well as for R$\acute{e}$nyi \cite{Kim(2010)R}, Tsallis \cite{Luo(2016)} and unified entropies \cite{KimBarry(2011)}.

However, the conventional scalar approach to entanglement monogamy suffers from a critical spectral blindness. A well-known manifestation of this limitation is the entanglement of formation, which, based on the Shannon-von Neumann entropy, fails to satisfy the standard CKW-type monogamy inequality for multi-qubit systems \cite{T.J.Osborne,Oliveira(2014),Bai3PRL,Bai(2014),Guo,Luo(2016),Sara(2016),R(2015),Khan(2019)}. Even for measures that do satisfy a monogamy inequality, such as concurrence or the R$\acute{e}$nyi-$\alpha$ entanglement for $\alpha\geq 2$, they collapse the high-dimensional Schmidt coefficient vector into a single real number. 
Consequently, two operationally distinct quantum states—for instance, a maximally entangled GHZ state and a non-maximally entangled GHZ-class state with identical von Neumann entropy—become indistinguishable under any scalar monogamy test. This loss of spectral information fundamentally limits our ability to certify high-dimensional entanglement resources in quantum networks \cite{LuoF} and device-independent protocols.

A promising approach to overcome this limitation is the recent axiomatic framework of entanglement-measure vectors introduced by Yang et al. \cite{yangx}. By replacing a scalar measure with a vector $\mathbf{E}$ whose components satisfy a weak majorization relation under local operations and classical communication (LOCC), this framework encodes more information about the entanglement. 
However, a critical question remains unanswered: does this vectorial formalism naturally inherit the structural constraints of entanglement, such as monogamy? In other words, can we establish a genuine vectorized monogamy relation, 
$\mathbf{E}(\rho_{A|BC}) \succ \mathbf{E}(\rho_{AB}) + \mathbf{E}(\rho_{AC})$, that goes beyond a set of independent scalar inequalities? Addressing this question is non-trivial, as the weak majorization condition does not automatically imply component-wise inequalities, and different components of the vector may exhibit conflicting behaviors under LOCC. Ref.~\cite{yangx} provides only the axiomatic framework, whereas our paper constructs an explicit computable R$\acute{e}$nyi‑$\alpha$ entanglement‑measure vector and establishes its vector monogamy relations.

In this work, we resolve this problem by constructing a specific entanglement-measure vector based on R$\acute{e}$nyi-$\alpha$ entropies. We demonstrate that this R$\acute{e}$nyi-entanglement vector not only satisfies all axiomatic requirements but also obeys a rigorous vectorized monogamy relation. This vectorial approach transforms the monogamy property from a single numerical bound to a multidimensional signature, capable of resolving spectral features that are not fully visible to any scalar measure. We further introduce the vector monogamy gap $\Delta \mathbf{E}_{\vec{\alpha}}$ and prove that for a $d$-dimensional GHZ-class state $|\psi\rangle_{ABC} = \sum_{i=0}^{d-1}\sqrt{\lambda_i}|iii\rangle$, $\Delta \mathbf{E}_{\vec{\alpha}}$ is parallel to $\vec{1}$ if and only if $\lambda_i = 1/d$ (maximally entangled). $\Delta \mathbf{E}_{\vec{\alpha}}$ serves as a spectral signature for high-dimensional GHZ-class states, enabling resource certification without full state tomography. Finally, we apply the vector monogamy to quantum networks. For networks composed of EPR pairs, two-party GHZ states and multi-party GHZ/W states, we prove necessary the condition on balancing the W and GHZ contributions, so that the vector majorization relation holds, providing a rigorous criterion for network topology certification.

\section{MONOGAMY relations based on ENTANGLEMENT-MEASURE VECTOR}\label{sec:preliminaries}

Let $\mathbf{x}=(x_1,\dots,x_n)$ and $\mathbf{y}=(y_1,\dots,y_n)$ be vectors in $\mathbb{R}^n$ with components sorted in non-increasing order: $x_1\ge\cdots\ge x_n$, $y_1\ge\cdots\ge y_n$. $\mathbf{x}$ \emph{majorizes} $\mathbf{y}$, denoted by $\mathbf{x}\succeq\mathbf{y}$, if $\sum_{i=1}^k x_i \ge \sum_{i=1}^k y_i$ for all $k=1,\dots,n-1$ and $\sum_{i=1}^n x_i = \sum_{i=1}^n y_i$. A weaker notion, \emph{weak majorization}, denoted by $\mathbf{x}\succ\mathbf{y}$, requires only the partial sum inequalities for all $k=1,\dots,n$ without the equality constraint on the total sum~\cite{ma}. Throughout this paper, all vectors are assumed to be sorted in non-increasing order unless stated otherwise.

Following Ref.~\cite{yangx}, an \emph{entanglement-measure vector} for a bipartite pure state $|\psi\rangle \in H_A\otimes H_B$ is defined as $\mathbf{E}(|\psi\rangle) = (E_1(|\psi\rangle),\dots,E_n(|\psi\rangle))$ satisfying three axioms:
\begin{itemize}
	\item[(v1)] Non-negativity: $E_i(|\psi\rangle)\ge 0$ for all $i$, with equality for all $i$ iff $|\psi\rangle$ is separable.
	\item[(v2)] Local unitary (LU) invariance: $\mathbf{E}(|\psi\rangle)=\mathbf{E}(|\phi\rangle)$ if $|\psi\rangle$ and $|\phi\rangle$ are locally equivalent under local unitary transformations.
	\item[(v3)] LOCC monotonicity: If $|\psi\rangle$ can be transformed into $|\phi\rangle$ by LOCC, then $\mathbf{E}(|\psi\rangle) \succ \mathbf{E}(|\phi\rangle)$.
\end{itemize}

Let $\mathbf{E}(\rho)=(E_1(\rho),\dots,E_n(\rho))$ be an entanglement-measure vector of state $\rho$. For a tripartite state $\rho_{ABC}$, we say $\mathbf{E}$ satisfies the \emph{vector monogamy relation} if
\begin{equation}
\mathbf{E}(\rho_{A|BC}) \succ \mathbf{E}(\rho_{AB}) + \mathbf{E}(\rho_{AC}),
\end{equation}
where $\rho_{AB}=\operatorname{Tr}_C(\rho_{ABC})$, $\rho_{AC}=\operatorname{Tr}_B(\rho_{ABC})$, $\succ$ denotes the weak majorization and addition is componentwise, see Fig. 1. Component‑wise inequalities trivially imply weak majorization for vectors already sorted in non‑increasing order. Thus, provided that the scalar inequalities
\begin{equation}
	E_i(\rho_{A|BC}) \ge E_i(\rho_{AB}) + E_i(\rho_{AC}),~~i=1,\dots,n
	\label{eq:scalar_monogamy}
\end{equation}
hold for all $i$ under a fixed ordering, we have the desired vector monogamy relation.
\begin{figure}
\centering
\includegraphics[width=1\columnwidth]{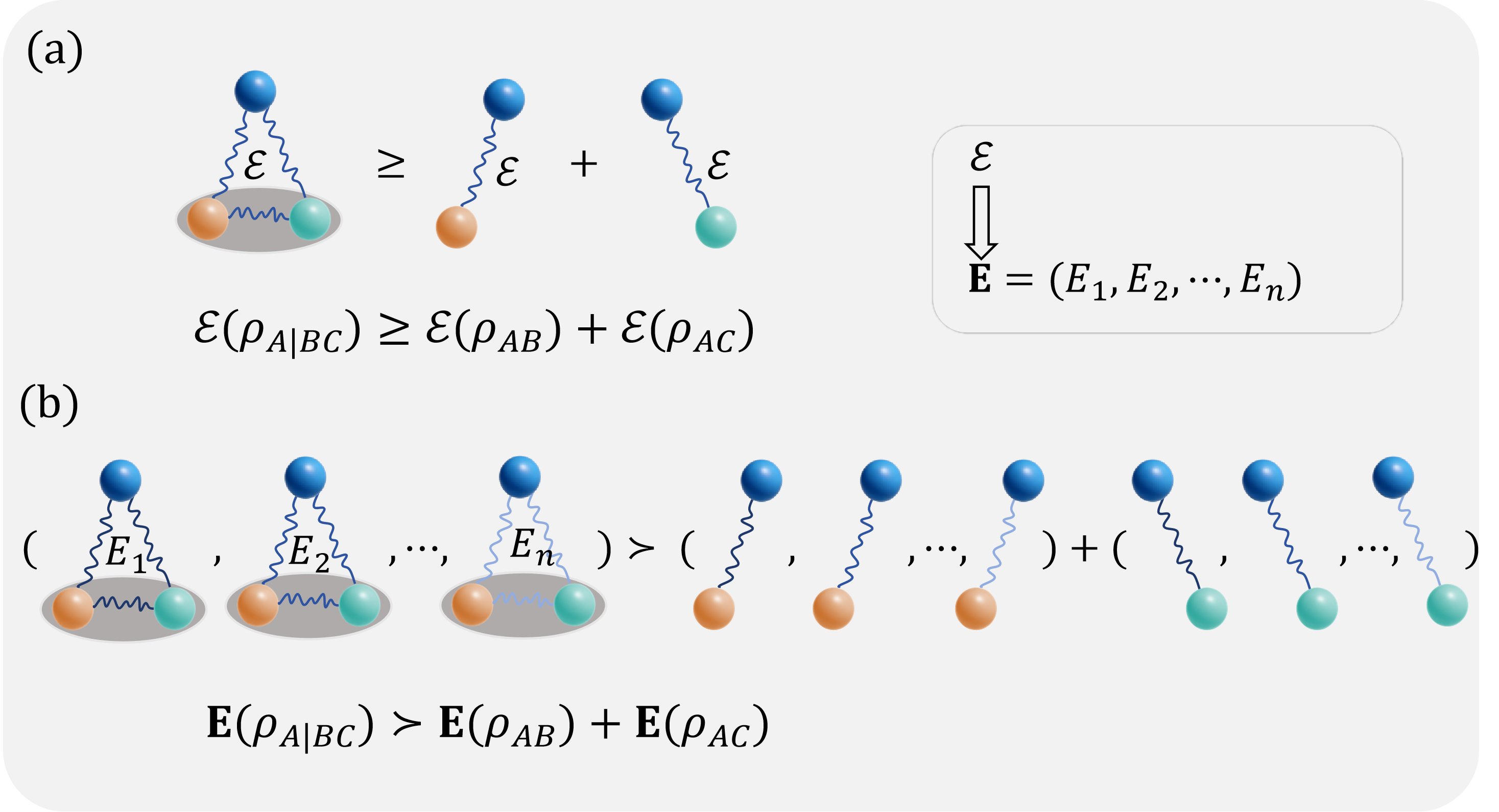}\\
\caption{Schematic comparison between the scalar and vector monogamy relations for the tripartite state $\rho_{ABC}$. (a) Scalar monogamy relation. (b) Vector monogamy relation.}
\end{figure}

For a bipartite pure state $|\psi\rangle_{AB}$ with reduced density matrix $\rho_A = \operatorname{Tr}_B(|\psi\rangle_{AB}\langle\psi|)$, 
the R$\acute{e}$nyi-$\alpha$ entanglement of $|\psi\rangle_{AB}$ is given by $E_\alpha(|\psi\rangle_{AB}) = S_\alpha(\rho_A)$, where the
R$\acute{e}$nyi-$\alpha$ entropy $S_\alpha(\rho_A)$ is defined by~\cite{Kim(2010)R},
\begin{equation}
	S_\alpha(\rho_A) = \frac{1}{1-\alpha}\log\operatorname{Tr}\rho_A^\alpha,~~\alpha>0,~\alpha\neq 1,
	\label{eq:renyi}
\end{equation}
which reduces to the von Neumann entropy in the limit $\alpha\to1$.

The R$\acute{e}$nyi-$\alpha$ entanglement is extended to mixed states $\rho_{AB}$ via convex roof extension,
\begin{equation}
	E_\alpha(\rho_{AB}) = \min_{\{p_i,|\psi_i\rangle\}} \sum_i p_i E_\alpha(|\psi_i\rangle_{AB}).
	\label{eq:convex_roof}
\end{equation}
with the minimization taking over all possible pure state decompositions of $\rho_{AB}=\sum_ip_i|\psi_i\rangle_{AB}\langle\psi|$.
Lemma 1 below has also been stated in Refs. \cite{ll,bb}. For completeness and readability, a self-contained proof of Lemma 1 is provided in Appendix A.

{\bf Lemma 1.} For any fixed bipartite pure state $|\psi\rangle_{AB}$, $E_\alpha(|\psi\rangle_{AB})$ is non‑increasing in $\alpha$.

Lemma~1 implies that the entanglement $E_\alpha(\rho_{AB})$ with different values of $\alpha$ probes different scales of the entanglement spectrum: smaller $\alpha$ emphasizes the Schmidt rank, while larger $\alpha$ magnifies the largest Schmidt coefficients. A single scalar $E_\alpha$ thus captures only a one-dimensional projection. To obtain a complete characterization, we define the \emph{Rényi-$\alpha$ entanglement vector} $\mathbf{E}_{\vec{\alpha}}$ for any vector $\vec{\alpha}=(\alpha_1,\alpha_2,...,\alpha_n)$,
\begin{equation}
\mathbf{E}_{\vec{\alpha}}(|\psi\rangle_{AB}) = \bigl(E_{\alpha_1}(|\psi\rangle_{AB}), E_{\alpha_2}(|\psi\rangle_{AB}), \dots, E_{\alpha_n}(|\psi\rangle_{AB})\bigr),
\label{eq:renyi_vector}
\end{equation}
with $0<\alpha_1<\alpha_2<\cdots<\alpha_n$.
We prove that this vector constitutes a proper entanglement‑measure vector, see proof in Appendix B.

{\bf Theorem 1.} For any bipartite pure state $|\psi\rangle_{AB}$, $\mathbf{E}_{\vec{\alpha}}(|\psi\rangle_{AB})$ satisfies axioms (v1)–(v3) and therefore constitutes a proper entanglement-measure vector.

Theorem 1 establishes that the R$\acute{e}$nyi-$\alpha$ entanglement vector 
$\mathbf{E}_{\vec{\alpha}}(|\psi\rangle_{AB})$ satisfies the three standard axioms of an entanglement‑measure vector. However, for multipartite systems, in particular, quantum networks constructed from independent entanglement sources, an additional property is indispensable: the additivity under tensor products. 
The R$\acute{e}$nyi-$\alpha$ entropy is additive under tensor products \cite{Kim(2010)R,yang2}, $S_\alpha(\rho_{A_1}\otimes \rho_{A_2})=S_\alpha(\rho_{A_1})+S_\alpha(\rho_{A_2})$.
For state $|\Psi\rangle_{A_1A_2B_1B_2}=|\psi\rangle_{A_1B_1}\otimes |\psi\rangle_{A_2B_2}$, we have $\rho_{A_1A_2}=\rho_{A_1}\otimes \rho_{A_2}$,
where $\rho_{A_i}=\Tr_{B_i}(|\psi\rangle_{A_iB_i}\langle\psi\rangle_{A_iB_i}|)$, $i=1,2$. Consequently, under bipartition $A_1A_2|B_1B_2$ we have
$E_{\alpha}(|\Psi\rangle_{A_1A_2B_1B_2})=S_{\alpha}(\rho_{A_1A_2})=S_\alpha(\rho_{A_1})+S_\alpha(\rho_{A_2})
=E_{\alpha}(|\psi\rangle_{A_1B_1})+E_{\alpha}(|\psi\rangle_{A_2B_2})$. Then the following proposition holds.

{\bf Proposition 1.} For $|\Psi\rangle_{A_1A_2B_1B_2}=|\psi\rangle_{A_1B_1}\otimes |\psi\rangle_{A_2B_2}$, the R$\acute{e}$nyi-$\alpha$ entanglement vector satisfies the additive relation, 
\begin{eqnarray*}
\mathbf{E}_{\vec{\alpha}}(|\Psi\rangle_{A_1A_2B_1B_2})=\mathbf{E}_{\vec{\alpha}}(|\psi\rangle_{A_1B_1})+\mathbf{E}_{\vec{\alpha}}(|\psi\rangle_{A_2B_2}).
\end{eqnarray*}


Extending the framework from bipartite to multipartite entanglement, we have the following conclusion, see proof in Appendix C.

{\bf Theorem 2.} For any $n$-qubit state $\rho_{A_1A_2\cdots A_n}$ and any R$\acute{e}$nyi-$\alpha$ entanglement vector with $2\le\alpha_1 < \alpha_2 < \cdots < \alpha_n$, the following vector monogamy relation holds:
\begin{eqnarray}\label{eq:vec_monogamy}
	\mathbf{E}_{\vec{\alpha}}(\rho_{A_1|A_2\cdots A_n}) \succ \sum_{i=2}^n \mathbf{E}_{\vec{\alpha}}(\rho_{A_1A_i}).
\end{eqnarray}

We note that the restriction $\alpha_i\ge 2$ originates from known scalar monogamy results for R$\acute{e}$nyi‑$\alpha$ entanglement; for $\alpha<2$ the scalar monogamy may fail, and hence the vector monogamy relation is not guaranteed.
By elevating the monogamy principle from a scalar inequality to a weak majorization relation between entanglement measure vectors, Theorem~2 provides a more complete and spectrally sensitive description of how quantum correlations can be distributed among multipartite systems. The R$\acute{e}$nyi entanglement vector $\mathbf{E}_{\vec{\alpha}}$ encodes spectral information through its dependence on the parameter vector $\vec{\alpha}$. For tripartite systems, the difference between the left-hand and right-hand sides of the monogamy relation $(\ref{eq:vec_monogamy})$ captures the amount of genuine multipartite entanglement. Similar to the usual residual entanglement, we define the vector monogamy gap $\Delta \mathbf{E}_{\vec{\alpha}}(\rho_{ABC})$ for a tripartite state $\rho_{ABC}$,
	\begin{equation}
		\Delta \mathbf{E}_{\vec{\alpha}}(\rho_{ABC}) := \mathbf{E}_{\vec{\alpha}}(\rho_{A|BC}) - \mathbf{E}_{\vec{\alpha}}(\rho_{AB}) - \mathbf{E}_{\vec{\alpha}}(\rho_{AC}).
		\label{eq:gap}
	\end{equation}

Physically, $\Delta \mathbf{E}_{\vec{\alpha}}$ quantifies the entanglement that is \textit{hidden} from any bipartite partitions and exists purely as genuine multipartite correlation. The geometric shape of $\Delta \mathbf{E}_{\vec{\alpha}}$—the pattern of its components as $\vec{\alpha}$ varies—acts as an unforgeable spectral signature of the quantum states. Genuine maximally entangled states, such as GHZ states, saturate the vector monogamy relation in a very particular way: all the components of $\Delta \mathbf{E}_{\vec{\alpha}}$ are equal, yielding a vector parallel to the all-ones vector $\vec{\mathbf{1}}$. In contrast, non-maximally entangled GHZ-class states or mixed states exhibit a strictly decreasing gap as $\alpha$ increases, reflecting the non-uniformity of their local spectra. Consequently, any deviation from the uniform gap pattern immediately signals a non-maximal or decohered resource. 

{\sf Example 1.} 	Consider the three-dimensional GHZ state,
	\begin{equation}
		|\mathrm{GHZ}\rangle_{ABC} = \frac{1}{\sqrt{3}}\bigl(|000\rangle + |111\rangle + |222\rangle\bigr).
	\end{equation}
For $\vec{\alpha} = (2, 3, \infty)$, the R$\acute{e}$nyi entanglement vector is $\mathbf{E}_{\vec{\alpha}}(|\mathrm{GHZ}\rangle) = (1.585, 1.585, 1.585)$, and the vector monogamy gap is $\Delta\mathbf{E}_{\vec{\alpha}}(|\mathrm{GHZ}\rangle)= (1.585, 1.585, 1.585)$ which is parallel to $\vec{\mathbf{1}}$.
	
Alternatively, for a tilted state,
	\begin{equation}
		|\psi_{\mathrm{tilt}}\rangle = \sqrt{0.6}|000\rangle + \sqrt{0.3}|111\rangle + \sqrt{0.1}|222\rangle
	\end{equation}
with a skewed Schmidt spectrum, direct computation yields $\mathbf{E}_{\vec{\alpha}}(|\psi_{\mathrm{tilt}}\rangle) = (1.120, 1.018, 0.737)$ and consequently $\Delta\mathbf{E}_{\vec{\alpha}}(|\psi_{\mathrm{tilt}}\rangle) = (1.120, 1.018, 0.737)$. This example shows that the vector monogamy gap acts as a spectral signature: the maximally entangled GHZ state yields a perfectly flat gap, whereas any non-uniformity in the Schmidt spectrum immediately manifests as a decreasing pattern across the components of $\Delta\mathbf{E}_{\vec{\alpha}}$, see Fig. 2.
\begin{figure}
	\centering
	\includegraphics[width=1\columnwidth]{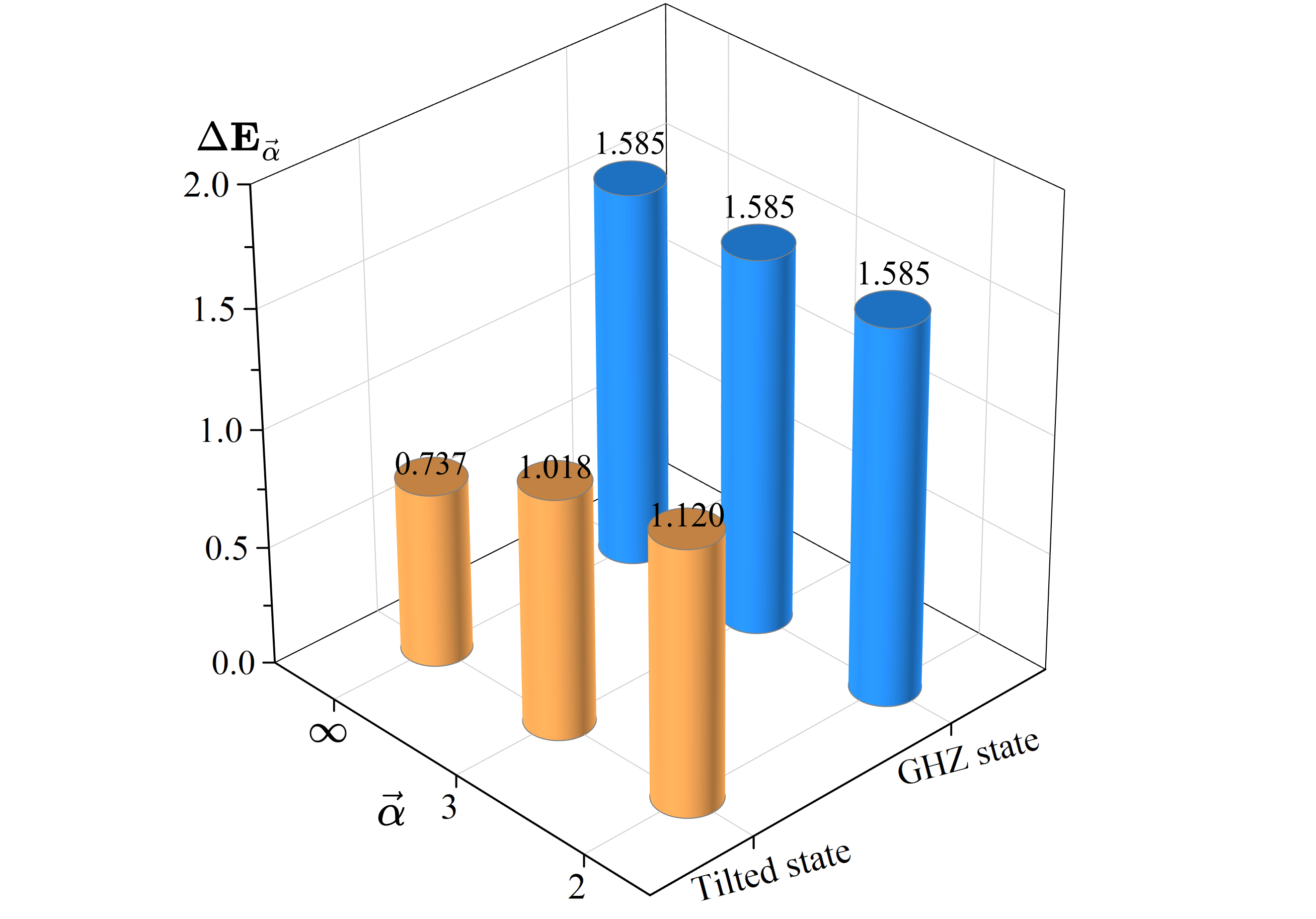}\\
	\caption{Comparison of the vector monogamy gap $\Delta\mathbf{E}_{\vec{\alpha}}$ for the  GHZ state and the tilted state at $\vec{\alpha}=(2, 3, \infty)$.}
\end{figure}

The R$\acute{e}$nyi entanglement vector also provides a powerful method for distinguishing quantum network topologies. Ref.~\cite{yang2} (Theorem~6) showed that quantum networks can be classified under local unitary operations using characteristic vectors of von Neumann entropies. However, a notable limitation is that networks containing cyclic subnetworks, for instance, a triangle of EPR pairs versus a triangle of GHZ states, can share the same scalar von Neumann entropy vector, rendering them indistinguishable by the approach. Using the spectral sensitivity of the R$\acute{e}$nyi-$\alpha$ entanglement vector, we now provide a direct resolution to this problem.

We first recall the canonical form of GHZ-class states under stochastic LOCC (SLOCC) equivalence.
A pure tripartite state $|\psi\rangle_{ABC}$ belongs to the \emph{GHZ class} if it can be written in the canonical form
	\begin{equation}
		|\psi\rangle_{ABC} = \sum_{i=0}^{d-1} \sqrt{\lambda_i}\, |i\rangle_A |i\rangle_B |i\rangle_C,
		\label{eq:ghz_form}
	\end{equation}
where $\lambda_i \ge 0$ and $\sum_{i=0}^{d-1} \lambda_i = 1$. If $\lambda_i = 1/d$ for all $i$, the state is said to be maximally entangled. The following theorem demonstrates that the pattern of the vector monogamy gap $\Delta\mathbf{E}_{\vec{\alpha}}$ serves as a sharp criterion for distinguishing the maximally entangled high-dimensional GHZ states from all others, see proof in Appendix~D.

{\bf Theorem 3.} The vector monogamy gap of a $d$-dimensional GHZ class state $|\psi\rangle_{ABC}$ satisfies
	\begin{equation}
		\Delta\mathbf{E}_{\vec{\alpha}} = \vec{\mathbf{1}} \cdot \log_2 d
		\label{eq:ghz_gap}
	\end{equation}
if and only if $|\psi\rangle_{ABC}$ is maximally entangled.

The above characterization naturally leads to a practical test for experimental or network settings. Specifically, for an unknown state subjected to the vector monogamy test, the observed gap immediately reveals whether the state is maximally entangled in the GHZ-class sense (see Fig.~2).

{\bf Corollary.}
	Let $\sigma_{ABC}$ be an unknown state subjected to the vector monogamy test, yielding an empirical gap $\Delta\mathbf{E}_{\vec{\alpha}}^{\mathrm{emp}}$. If $\Delta\mathbf{E}_{\vec{\alpha}}^{\mathrm{emp}}$ exhibits any componentwise variance, i.e., there exist indices $i,j$ such that $\Delta E_{\alpha_i}^{\mathrm{emp}} \neq \Delta E_{\alpha_j}^{\mathrm{emp}}$, then $\sigma_{ABC}$ is either
(i) a statistically mixed state (not a pure GHZ-class state), or
(ii) a pure but non-maximally entangled GHZ-class state.

In a practical quantum internet setup, nodes Alice, Bob and Charlie perform local random measurements to reconstruct the diagonal elements of their local density matrices, and then compute $\mathbf{E}_{\vec{\alpha}}$ for a small set of parameters, e.g., $\alpha \in \{2, 3, \infty\}$. If $\Delta E_2 \approx \Delta E_3 \approx \Delta E_\infty$ matches the theoretical maximum $\log_2 d$, the GHZ resource is certified as maximally entangled. If a deficit is observed in any specific component (e.g., $\Delta E_\infty \ll \Delta E_2$), the network automatically identifies a spectral attack. The resource state is either improperly prepared or decoherent during transmission. By turning scalar thresholds to vector saturation analysis, Theorem~3 enables the detection of adversarial states that manipulate eigenvalue distributions. The ``deficit" in specific components of $\mathbf{E}_{\vec{\alpha}}$ acts as a highly sensitive spectral alarm, ensuring that only perfect resources propagate through the quantum internet backbone.

It is worth contrasting our vector‑gap criterion with existing GHZ‑state certification approaches. Widely adopted schemes include entanglement witnesses, fidelity witnesses, and scalar entropy based tests. Entanglement or fidelity witnesses can verify whether a state lies in the vicinity of an ideal GHZ state, yet they generally cannot resolve the underlying Schmidt spectral structure: distinct states with different eigenvalue distributions may still pass the same witness test. Certification built upon a single scalar entropy (e.g., von Neumann entropy or one fixed‑$\alpha$ Rényi entropy) suffers from spectral blindness: a maximally‑entangled GHZ state and a non‑maximal GHZ‑class state can yield identical scalar entropy values and thus become indistinguishable. Our vector monogamy gap $\Delta E_{\vec{\alpha}}$ circumvents this limitation by inspecting multiple Rényi‑$\alpha$ components simultaneously. For pure GHZ‑class states, the necessary‑and‑sufficient condition $\Delta E_{\vec{\alpha}} \propto \vec{1}$ demands uniformity across all gap components. This multi‑component constraint rejects adversarial states that reproduce one scalar entropy value but possess skewed Schmidt spectra. We stress that our method is not intended to replace witness‑based verification. Instead, it provides a complementary spectral diagnostic: once local reduced density matrices are already measured, the vector gap can be evaluated without extra global measurements, which is particularly useful for quantum‑network scenarios aiming to spot spoofed non‑maximal GHZ resources.

\section{ENTANGLEMENT vector monogamy RELATION OF QUANTUM NETWORKS}

In multipartite quantum systems, the monogamy of entanglement dictates how bipartite correlations can be distributed among multiple parties. Standard scalar measures—such as von Neumann entropy or concurrence—often fail to capture the complete structural features of high-dimensional entanglement. Our R\'enyi entanglement-measure vector $\mathbf{E}_{\vec{\alpha}} = (E_{\alpha_1}, \dots, E_{\alpha_n})$, $0 < \alpha_1 < \alpha_2 < \dots < \alpha_n$, encodes the spectral information across multiple entropy orders.

Large-scale quantum networks naturally admit local tensor product structures, where the global state is built from independent entangled resources shared between subsets of nodes. A natural question then arises: how do the vectorized monogamy relations, established in Theorem~2 for general $n$-qubit states, manifest in these specific network topologies? We next prove that the R\'enyi-$\alpha$ entanglement-measure vector satisfies rigorous monogamy relations in quantum networks consisting of generalized EPR states, GHZ states and W states, see Fig. 3.
\begin{figure}
	\centering
	\includegraphics[width=1\columnwidth]{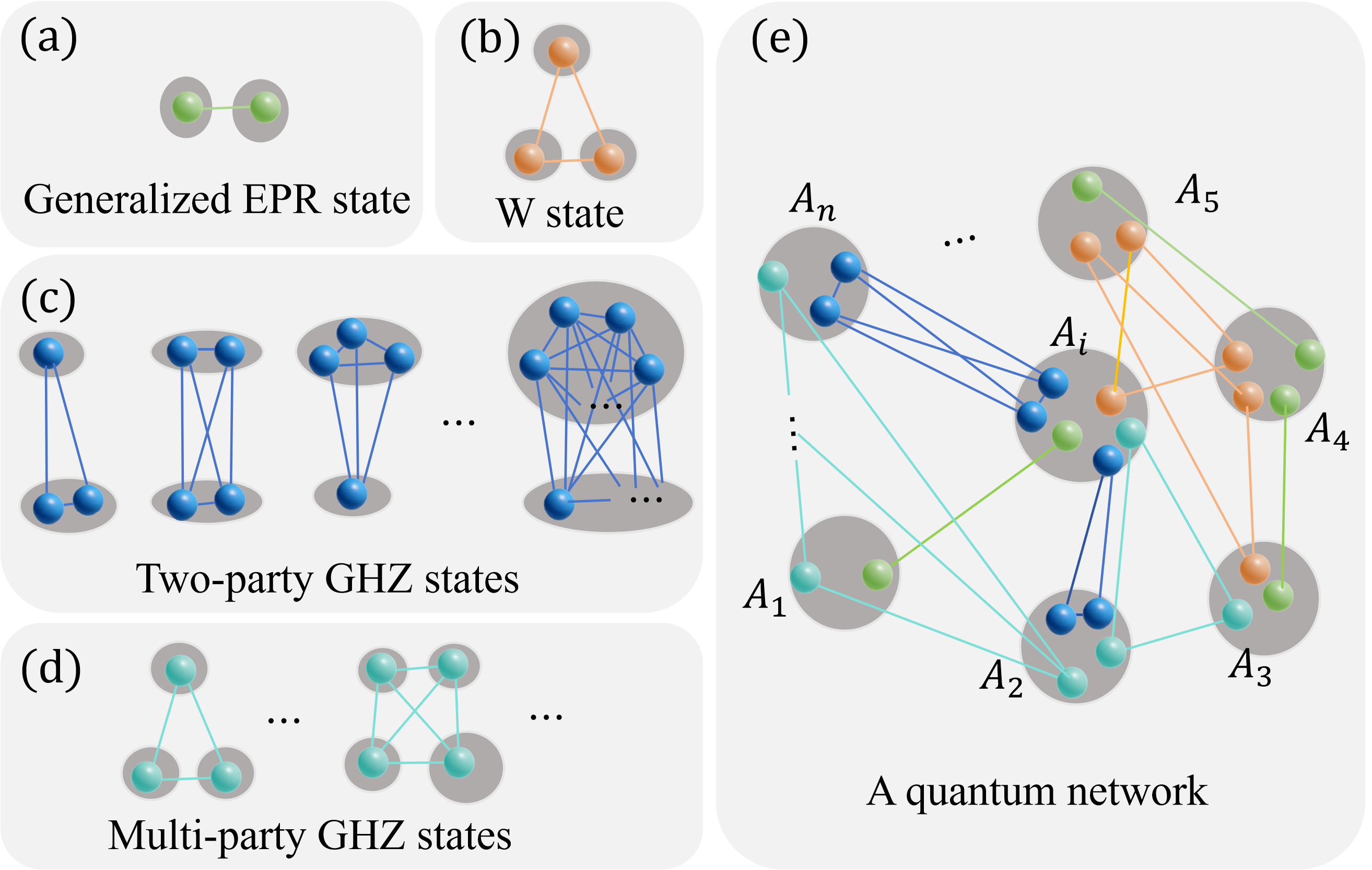}\\
	\caption{Schematic illustration of representative entangled states and a quantum network. (a) Generalized EPR state. (b) W state. (c) Two-party GHZ states. (d) Multi-party GHZ states. (e) An example of an $n$-party quantum network composed of these entangled states.}
\end{figure}

Consider an $n$-partite entangled quantum network $N_q(A,\xi)$, where $A = \{A_1,\dots,A_n\}$ denotes the set of parties and $\xi$ denotes the collection of entangled states. Any two parties $A_i$ and $A_j$ may share the following resources: generalized EPR states: $|\phi_\theta\rangle = \cos\theta\,|00\rangle + \sin\theta\,|11\rangle$, two-party shared GHZ states: $|\phi_\psi\rangle = \cos\psi\,|0\rangle^{\otimes m} + \sin\psi\,|1\rangle^{\otimes m}$ with $m \ge 3$, 
reduced two-party states obtained by tracing out the remaining parties of multi-party shared generalized GHZ states. The total state of the network is a local tensor product of these individual resources.
The following theorem establishes the vector monogamy relation for such networks. The proof of the theorem relies crucially on the additivity property (Proposition~1) and the scalar monogamy results for EPR and GHZ states, see proof in Appendix~E.

{\bf Theorem 4.} For the quantum network $N_q(A,\xi)$, the R\'enyi-$\alpha$ entanglement distribution satisfies the following vector monogamy relation, 
	\begin{equation}\label{TH4}
		\mathbf{E}_{\vec{\alpha}}(\rho_{A_i|\bar{A}_i}) \succ \sum_{\substack{j=1 \\ j \neq i}}^{n} \mathbf{E}_{\vec{\alpha}}(\rho_{A_i A_j})
	\end{equation}
for $0 < \alpha_1 < \alpha_2 < \dots < \alpha_n$,
where ``$\succ$" becomes an equality if and only if all GHZ states are shared by exactly two parties, i.e., no multi-party GHZ correlations are present.
	
Theorem~4 generalizes the usual scalar monogamy relations for EPR and GHZ states to vectorized ones. When all GHZ states are bipartite partitioned (shared by exactly two parties), the majorization saturates, reflecting that such quantum network contains no genuine tripartite entanglement contributing to the gap between the left-hand and right-hand sides of (\ref{TH4}).	
	
We next examine the robustness of the network certification criterion against quantum noise. Two distinct points should be clarified. First, the vector monogamy majorization inequalities established in Theorems 2 and 4 hold for general mixed $n$-qubit states with $\alpha \ge 2$, so they remain mathematically valid under decoherence and noise. Any observed violation of these bounds would signal measurement imperfections or unaccounted noise sources. Second, the flat-gap certification condition $\Delta E_{\vec{\alpha}} \propto \vec{1}$ from Theorem 3 is necessary and sufficient only for pure GHZ-class states. Once noise enters and renders the state mixed, this exact flat-gap condition can no longer rigorously certify a maximal pure GHZ state. For weak noise, small component-wise deviations from a uniform profile can be accommodated within experimental error bars. For strong noise, state mixing distorts the spectral pattern of the vector gap, and the criterion functions as a heuristic spectral alarm rather than an exact necessary-and-sufficient certificate.
	
We now extend the analysis to networks including W states. Consider the tripartite W state, 
\begin{equation}\label{wstate}
	|W\rangle_{ABC} = \frac{1}{\sqrt{3}}\bigl(|100\rangle + |010\rangle + |001\rangle\bigr).
\end{equation}
The R\'enyi-$\alpha$ entanglements with respect to the bipartition $A|BC$ and the reduced two-qubit states $\rho_{AB}$, $\rho_{AC}$ of $|W\rangle_{ABC}$ are respectively
\begin{align*}
	&E_\alpha(|W\rangle_{A|BC}) = \frac{1}{1-\alpha}\log\left[\left(\frac{1}{3}\right)^\alpha + \left(\frac{2}{3}\right)^\alpha\right], \\
	&E_\alpha(\omega_{AB}) = E_\alpha(\omega_{AC}) \\&= \frac{1}{1-\alpha}\log\left[\left(\frac{3-\sqrt{5}}{6}\right)^\alpha + \left(\frac{3+\sqrt{5}}{6}\right)^\alpha\right].
\end{align*}
where $\omega_{AB}=\mathrm{Tr}_C(|W\rangle_{ABC})$ and $\omega_{AC}=\mathrm{Tr}_B(|W\rangle_{ABC})$. For $0 < \alpha < 1.45$, one has $E_\alpha(|W\rangle_{A|BC}) \le E_\alpha(\omega_{AB}) + E_\alpha(\omega_{AC})$. Hence the W state does not satisfy the standard monogamy inequality for these $\alpha$ values. 

Nevertheless, when W states appear alongside GHZ states $\sigma=\frac{1}{\sqrt{2}}\bigl(|000\rangle + |111\rangle\bigr)$ in a network, the combined monogamy relation can be restored. We define the function
 \begin{equation}
	H(\alpha) = \frac{1}{1-\alpha}\log\frac{(x^\alpha + y^\alpha)^2}{p^\alpha + q^\alpha},
\end{equation}
with $x = \frac{3-\sqrt{5}}{6}$, $y = \frac{3+\sqrt{5}}{6}$, $p = \frac{1}{3}$, $q = \frac{2}{3}$. For a fixed $\alpha$, let $\alpha(n)$ be a positive integer satisfying $\alpha(n) \le \big\lfloor 1/H(\alpha) \big\rfloor$. Then, for a network consisting of $\alpha(n)$ copies of $|W\rangle$ and one GHZ state shared among three parties, the following scalar inequality holds:
$ \alpha(n)E_\alpha(|W\rangle_{A|BC})+E_\alpha(|GHZ\rangle_{A|B_1B_2})\geq \alpha(n)E_\alpha(\omega_{AB})+\alpha(n)E_\alpha(\omega_{AB})$.
$\alpha(n)$ quantifies how many W‑type deficits can be compensated by a single GHZ‑type resource for given $\alpha$. This inequality ensures that the presence of sufficient GHZ entanglement overcomes the monogamy deficit of the W states, restoring the overall monogamy relation for the composite system.

We now formalize the network model that includes both types of resources. Consider an $n$-partite quantum network $N_q^1(A, \xi)$, where any two parties $A_i$ and $A_j$ share $s_j$ EPR states $\varrho=\frac{1}{\sqrt{2}}\,(|00\rangle + |11\rangle)$, $t_j$ two-party GHZ states $\sigma$, $k_j$ two-party reduced states of GHZ states $\delta=\frac{1}{2}(|00\rangle\langle 00|+|11\rangle\langle 11|)$, and $l_j$ reduced states of W states $\omega = \frac{1}{3}(|00\rangle\langle 00| + |10\rangle\langle 10|+|01\rangle\langle 01|+|10\rangle\langle 01|+|01\rangle\langle 10|)$.
The total state of the $n$-partite system is then given by the tensor product,
	\begin{eqnarray*}
		\rho_{A_1\cdots A_n} = \bigotimes_{\substack{i,j=1 \\ j \neq i}}^{n} \left( \bigotimes_{s=1}^{s_j} \varrho^{(s)}_{i;j} \otimes \bigotimes_{t=1}^{t_j} \sigma^{(t)}_{i;j}\otimes \bigotimes_{k=1}^{k_j} \delta^{(k)}_{i;j} \otimes \bigotimes_{l=1}^{l_j} \omega^{(l)}_{i;j}\right).
	\end{eqnarray*}
Thus, the global network state is the tensor product of elementary resource states, including EPR, GHZ, and W states.
The local marginal state is obtained by tracing out all parties other than a single node $A_i$ from the global network state.
The pairwise reduced mixed state is constructed by tracing out all parties except two from a multipartite resource. For instance, tracing out one party from the tripartite $|W\rangle_{ABC}$ yields the two-qubit mixed reduced state $\omega_{AB}$.
The following theorem establishes the vector monogamy relation for such mixed-resource networks, see proof in Appendix~F.
	
{\bf Theorem 5.} Consider an $n$-partite quantum network $N_q^1(A,\xi)$. If $l_j \le \alpha(n) k_j$ for all $j$, then the R$\acute{e}$nyi-$\alpha$ entanglement distribution satisfies the vector monogamy relation for $0 < \alpha_1 < \alpha_2 < \dots < \alpha_n$,
\begin{equation}
	\mathbf{E}_{\vec{\alpha}}(\rho_{A_i|\bar{A}_i}) \succ \sum_{\substack{j=1\\j\neq i}}^{n} \mathbf{E}_{\vec{\alpha}}(\rho_{A_iA_j}),
	\label{eq:network_ghz_w_monogamy}
\end{equation}
where $l_j$ and $k_j$ denote per‑pair resource counts introduced in the preceding paragraph.

The condition $l_j \le \alpha(n) k_j$ in Theorem 5 quantifies the permissible ratio between the W-type and GHZ-type resources in the network. Intuitively, each GHZ pair can ``compensate'' for up to $\alpha(n)$ W pairs in terms of their contribution to the monogamy deficit.

\section{Conclusion}
We have presented a proper entanglement measure vector--the R$\acute{e}$nyi-$\alpha$ entropy, and developed a vectorized theory of entanglement monogamy based on R$\acute{e}$nyi-$\alpha$ entanglement measure vector. Unlike scalar monogamy inequalities, our framework preserves full spectral information and elevates the monogamy relations from scalar constraints to majorization ordering between entanglement vectors. Our results establish three main advances. First, for any $n$-qubit states with $\alpha \ge 2$, the vector monogamy relation $\mathbf{E}_{\vec{\alpha}}(\rho_{A_1|A_2\cdots A_n}) \succ \sum_{i=2}^n \mathbf{E}_{\vec{\alpha}}(\rho_{A_1A_i})$ holds. Second, the vector monogamy gap $\Delta\mathbf{E}_{\vec{\alpha}}$ serves as a spectral signature: for a $d$-dimensional GHZ-type state, $\Delta\mathbf{E}_{\vec{\alpha}} \propto \vec{1}$ if and only if the state is maximally entangled. Third, we extend vector monogamy to quantum networks of EPR, GHZ and W states, providing a rigorous topology certification criterion.

Our framework offers potential practical implications. The scalar entropic measures of quantum entanglement cannot distinguish a maximally entangled GHZ state from a non-maximal one with identical entropy, nor can they differentiate independent EPR pairs from networks containing genuine tripartite GHZ correlations. {\color{red}Our} results  suffice to certify a $d$-dimensional GHZ state for quantum networks by estimating the local R$\acute{e}$nyi entropies for $\alpha = 2,3,\infty$. A deficit in the high-$\alpha$ components such as $\Delta E_\infty \ll \Delta E_2$, signals a tilted or decohered state, acting as a spectral alarm. Moreover, the vector monogamy relation can distinguish two-party from multi-party entanglement sources, preventing spoofing in quantum repeater chains.

Several open questions remain. For qudit systems, the scalar monogamy of R$\acute{e}$nyi entropy is less understood. Whether the vector relation extends to this setting is an important open problem. A direct operational interpretation of entanglement-measure vectors as resource conversion conditions deserves further investigation. Experimentally, testing the vector gap on photonic or trapped-ion platforms with $d=3,4$ is feasible and would provide a powerful demonstration.
To practically evaluate the vector monogamy gap $\Delta E_{\vec{\alpha}}$, full global state tomography of the multipartite state is not required. One only needs to reconstruct the local reduced density matrix for each subsystem via local measurements. For photonic setups, local Pauli‑basis measurements at each output node suffice to reconstruct each local density matrix, from which we numerically compute the R$\acute{e}$nyi‑$\alpha$ entropies for a small set of chosen parameters such as $\alpha=\{2,3,\infty\}$. For trapped‑ion and superconducting‑qubit systems, single‑qubit local state tomography is a well‑established routine experimental technique with moderate measurement overhead. Notably, the measurement cost scales with the local Hilbert‑space dimension rather than the exponentially‑large global multipartite Hilbert space, which becomes a practical advantage especially for high‑dimensional GHZ‑class states. For realistic noisy experimental data, one obtains an empirical vector gap $\Delta E_{\vec{\alpha}}^{\text{emp}}$, and component‑wise deviations from a flat uniform profile can serve as a spectral alarm to flag non‑maximal resources.
 Moreover, the notion of a ``vector gap'' as a spectral signature may be extended to other quantum resource theories including coherence, imaginarity and non-Gaussianity.

In conclusion, entanglement monogamy is not merely a scalar constraint but a vector‑valued one. By replacing a single number with a vector of R$\acute{e}$nyi entropies, we have exposed the full spectrum of entanglement distribution. The vector monogamy gap provides a crisp, experimentally accessible criterion for certifying maximally entangled high-dimensional GHZ states—a task impossible with any scalar measures. Such vectorized perspective provides a useful tool in dealing with quantum information processing like quantum network certifications.

\bigskip
\noindent{\bf Acknowledgments}\, \,
This work was supported in part by the National Natural Science Foundation of China (NSFC) under Grants No. 12301582 and No. 12171044; GDSTA: SKXRC2025442; the specific research fund of the Innovation Platform for Academicians of Hainan Province under Grant No. YSPTZX202215; Guangdong Basic and Applied Basic Research Foundation under Grants No. 2024A1515030023; Start-up Funding of Guangdong Polytechnic Normal University No. 2021SDKYA178; Start-up Funding of Dongguan University of Technology No. 221110084.

\section{\bf Appendix}

\maketitle

\subsection{\bf A. Proof of Lemma 1}

\begin{proof}
	
	We need to show that for a fixed bipartite pure state $|\psi\rangle_{AB}$, the R$\acute{e}$nyi entanglement $E_\alpha(|\psi\rangle_{AB}) = S_\alpha(\rho_A)$ is non‑increasing in $\alpha$, where $\rho_A = \operatorname{Tr}_B(|\psi\rangle_{AB}\langle\psi|)$ is the reduced density matrix. Equivalently, we prove that the R$\acute{e}$nyi entropy $S_\alpha(\rho_A)$ is a non‑increasing function of $\alpha$ for $\alpha > 0$, $\alpha \neq 1$, with the understanding that the monotonicity extends continuously to $\alpha = 1$ ($S_1(\rho) = -\operatorname{Tr}(\rho\log\rho)$ is the von Neumann entropy).
	
	Let $\rho = \sum_{i=1}^d \lambda_i |i\rangle\langle i|$ be the spectral decomposition of $\rho$ with $\lambda_i \ge 0$ and $\sum_i \lambda_i = 1$. Define
	\begin{equation*}
		g(\alpha) := \sum_{i=1}^d \lambda_i^\alpha, ~~ S_\alpha(\rho) = \frac{1}{1-\alpha} \log g(\alpha).
	\end{equation*}
	Differentiating with respect to $\alpha$ yields
	\begin{equation}
		\frac{d}{d\alpha} S_\alpha(\rho)
		= \frac{1}{(1-\alpha)^2}
		\left[ (1-\alpha) \frac{g'(\alpha)}{g(\alpha)} + \log g(\alpha) \right],
		\label{eq:renyi_derivative}
	\end{equation}
	where
	\begin{equation*}
		g'(\alpha) = \sum_{i=1}^d \lambda_i^\alpha \log \lambda_i.
	\end{equation*}
	
	To establish the monotonicity, it suffices to show that the bracketed term in Eq.~\eqref{eq:renyi_derivative} is nonpositive for all $\alpha > 0$, $\alpha \neq 1$.
	Note that the function $F(\alpha) := \log g(\alpha)$ is convex, since
	\begin{equation*}
		F''(\alpha) = \frac{g''(\alpha)g(\alpha) - [g'(\alpha)]^2}{[g(\alpha)]^2} \ge 0,
	\end{equation*}
	where the inequality follows from the Cauchy--Schwarz inequality,
	\begin{eqnarray*}
		[g'(\alpha)]^2
		&=& \left( \sum_i \lambda_i^\alpha \log \lambda_i \right)^2
		\nonumber\\ &\le& \left( \sum_i \lambda_i^\alpha \right)
		\left( \sum_i \lambda_i^\alpha (\log \lambda_i)^2 \right)
		\nonumber\\ &=& g(\alpha) g''(\alpha).
	\end{eqnarray*}
	Consequently, $F'(\alpha) = g'(\alpha)/g(\alpha)$ is nondecreasing in $\alpha$.
	
	Now consider two cases.
	
	\medskip
	\noindent Case 1: $\alpha > 1$. By the mean value theorem applied to the convex function $F$ on the interval $[1, \alpha]$, we have
	\begin{equation*}
		F'(\alpha) \ge \frac{F(\alpha) - F(1)}{\alpha - 1}.
	\end{equation*}
	Since $F(1) = \log g(1) = \log(1) = 0$, one gets
	\begin{equation*}
		\frac{g'(\alpha)}{g(\alpha)} \ge \frac{\log g(\alpha)}{\alpha - 1},
	\end{equation*}
	namely,
	\begin{equation*}
		(1-\alpha)\frac{g'(\alpha)}{g(\alpha)} + \log g(\alpha) \le 0.
	\end{equation*}
	Thus, by Eq.~\eqref{eq:renyi_derivative}, we have $d S_\alpha(\rho)/d\alpha \le 0$.
	
	\medskip
	\noindent Case 2: $0 < \alpha < 1$. Applying the mean value theorem on the interval $[\alpha, 1]$ yields
	\begin{equation*}
		F'(\alpha) \le \frac{F(1) - F(\alpha)}{1 - \alpha}.
	\end{equation*}
	Again using $F(1)=0$, we obtain
	\begin{equation*}
		\frac{g'(\alpha)}{g(\alpha)} \le \frac{-\log g(\alpha)}{1 - \alpha}
		= \frac{\log g(\alpha)}{\alpha - 1},
	\end{equation*}
	where the inequality follows from the fact that the denominator $\alpha-1$ is negative. Multiplying both sides by $(1-\alpha)$ one has
	\begin{equation*}
		(1-\alpha)\frac{g'(\alpha)}{g(\alpha)} \ge \log g(\alpha),
	\end{equation*}
	that is,
	\begin{equation*}
		(1-\alpha)\frac{g'(\alpha)}{g(\alpha)} + \log g(\alpha) \le 0.
	\end{equation*}
	Therefore, by Eq.~\eqref{eq:renyi_derivative}, again $d S_\alpha(\rho)/d\alpha \le 0$.
	
	\medskip
	Combining both cases, we conclude that for all $\alpha > 0$,
	\begin{equation*}
		\frac{d}{d\alpha} S_\alpha(\rho) \le 0,
	\end{equation*}
	with the equality attained if and only if $\rho$ is maximally mixed (i.e., $\lambda_i = 1/d$ for all $i$). Hence $S_\alpha(\rho)$ is nonincreasing in $\alpha$, i.e.,
	$\alpha_1 < \alpha_2 \quad \Longrightarrow \quad S_{\alpha_1}(\rho) \ge S_{\alpha_2}(\rho)$.
\end{proof}

\subsection{\bf B. Proof of Theorem 1}

\begin{proof}
	We aim to show that the R$\acute{e}$nyi entanglement vector
	\begin{equation*}
		\mathbf{E}_{\vec{\alpha}}(|\psi\rangle_{AB}) = \bigl( E_{\alpha_1}(|\psi\rangle_{AB}), E_{\alpha_2}(|\psi\rangle_{AB}), \dots, E_{\alpha_n}(|\psi\rangle_{AB}) \bigr),
		\label{eq:renyi_vector_def}
	\end{equation*}
	with distinct parameters $0 < \alpha_1 < \alpha_2 < \dots < \alpha_n$, satisfies the three axioms of an entanglement-measure vector introduced in Ref.~\cite{yangx}. Recall that for a bipartite pure state $|\psi\rangle_{AB}$, the R$\acute{e}$nyi-$\alpha$ entanglement is defined as $E_\alpha(|\psi\rangle_{AB}) = S_\alpha(\rho_A)$, where $\rho_A = \operatorname{Tr}_B(|\psi\rangle_{AB}\langle\psi|)$ is the reduced density matrix and $S_\alpha(\rho) = \frac{1}{1-\alpha}\log\operatorname{Tr}(\rho^\alpha)$ is the R$\acute{e}$nyi entropy. We verify each axiom in turn.
	
	\paragraph{ (v1): Non-negativity and vanishing for separable states.}
	For a separable pure state $|\psi\rangle_{AB} = |\phi\rangle_A \otimes |\chi\rangle_B$, the reduced density matrix of subsystem $A$ is $\rho_A = |\phi\rangle\langle\phi|$, which is a rank-one projection operator. Since $\rho_A$ is idempotent, we have $\rho_A^\alpha = \rho_A$ for any $\alpha > 0$. Consequently,
	$\operatorname{Tr}(\rho_A^\alpha) = \operatorname{Tr}(\rho_A) = 1$. Thus each component $E_{\alpha_i}(|\psi\rangle_{AB}) = S_{\alpha_i}(\rho_A) = 0$, and the vector $\mathbf{E}_{\vec{\alpha}}(|\psi\rangle_{AB})$ is the zero vector. Non-negativity follows from the fact that $S_\alpha(\rho_A) \ge 0$ for any density matrix $\rho_A$. Hence axiom (v1) is satisfied.
	
	\paragraph{(v2): Invariance under local unitary operations.}
	Let $U_A \otimes U_B$ be a local unitary transformation acting on $|\psi\rangle_{AB}$. The reduced density matrix of the transformed  state on subsystem $A$ is
	\[
	\rho_A' = \operatorname{Tr}_B\bigl[ (U_A \otimes U_B) |\psi\rangle_{AB}\langle\psi| (U_A^\dagger \otimes U_B^\dagger) \bigr] = U_A \rho_A U_A^\dagger.
	\]
	Unitary invariance of the trace implies
	\[
	\operatorname{Tr}\bigl((\rho_A')^\alpha\bigr) = \operatorname{Tr}\bigl(U_A \rho_A^\alpha U_A^\dagger\bigr) = \operatorname{Tr}(\rho_A^\alpha).
	\]
	Therefore $S_{\alpha_i}(\rho_A') = S_{\alpha_i}(\rho_A)$ for each $\alpha_i$, which gives $E_{\alpha_i}(|\psi\rangle_{AB}) = E_{\alpha_i}(|\phi\rangle_{AB})$ whenever $|\psi\rangle_{AB}$ and $|\phi\rangle_{AB}$ are related by local unitary operations. Consequently, $\mathbf{E}_{\vec{\alpha}}(|\psi\rangle_{AB}) = \mathbf{E}_{\vec{\alpha}}(|\phi\rangle_{AB})$, satisfying the axiom (v2).
	
	\paragraph{(v3): Weak majorization under LOCC.}
	By the Nielsen's theorem~\cite{nie}, a bipartite pure state $|\psi\rangle_{AB}$ can be transformed into another pure state $|\phi\rangle_{AB}$ via LOCC if and only if the Schmidt coefficient vector $\boldsymbol{\lambda} = (\lambda_1,\dots,\lambda_d)$ of $|\psi\rangle_{AB}$ is weakly majorized by the Schmidt coefficient vector $\boldsymbol{\eta} = (\eta_1,\dots,\eta_d)$ of $|\phi\rangle_{AB}$, denoted $\boldsymbol{\lambda} \prec \boldsymbol{\eta}$. That is, for all $k = 1,\dots,d$,
	\[
	\sum_{i=1}^k \lambda_i^\downarrow \le \sum_{i=1}^k \eta_i^\downarrow,
	\]
	where the superscript $\downarrow$ indicates components sorted in non-increasing order.
	
	Since the R$\acute{e}$nyi entropy $S_\alpha(\rho) = \frac{1}{1-\alpha}\log\sum_i \lambda_i^\alpha$ is a Schur-concave function of the eigenvalue spectrum $\{\lambda_i\}$ for all $\alpha > 0$, if $\boldsymbol{\lambda} \prec \boldsymbol{\eta}$, then $S_\alpha(\boldsymbol{\lambda}) \ge S_\alpha(\boldsymbol{\eta})$. Hence, $\boldsymbol{\lambda} \prec \boldsymbol{\eta}$ implies that
	\[
	E_{\alpha_i}(|\psi\rangle_{AB}) = S_{\alpha_i}(\boldsymbol{\lambda}) \ge S_{\alpha_i}(\boldsymbol{\eta}) = E_{\alpha_i}(|\phi\rangle_{AB}) \quad 
	\]
	for each $\alpha_i$.
	
	Note that for any $k = 1,\dots,n$, the sum of the largest $k$ components of $\mathbf{E}_{\vec{\alpha}}(|\psi\rangle_{AB})$ satisfies
	\[
	\sum_{i=1}^k E_{\alpha_i}(|\psi\rangle_{AB}) \ge \sum_{i=1}^k E_{\alpha_i}(|\phi\rangle_{AB}),
	\]
	where the inequality follows from the componentwise inequalities (since the components are ordered in decreasing $\alpha$, and Lemma~1 guarantees $E_{\alpha_1} \ge E_{\alpha_2} \ge \dots \ge E_{\alpha_n}$). This is precisely the definition of weak majorization: $\mathbf{E}_{\vec{\alpha}}(|\psi\rangle_{AB}) \succ \mathbf{E}_{\vec{\alpha}}(|\phi\rangle_{AB})$. Hence axiom (v3) holds.
	
	Having verified that $\mathbf{E}_{\vec{\alpha}}(|\psi\rangle_{AB})$ satisfies all three axioms—non-negativity with vanishing on separable states (v1), local unitary invariance (v2), and weak majorization under LOCC (v3)—we conclude that the R$\acute{e}$nyi entanglement vector constitutes a valid entanglement-measure vector for bipartite pure states. This completes the proof of Theorem~1.
\end{proof}

\subsection{\bf C. Proof of Theorem 2}

\begin{proof}
	Theorem~2 asserts that for any $n$-qubit state $\rho_{A_1A_2\cdots A_n}$ and any R$\acute{e}$nyi entanglement vector $\mathbf{E}_{\vec{\alpha}} = (E_{\alpha_1}, E_{\alpha_2}, \dots, E_{\alpha_n})$ with parameters satisfying $2 \le \alpha_1 < \alpha_2 < \dots < \alpha_n$, the following weak majorization relation holds:
	\begin{equation}
		\mathbf{E}_{\vec{\alpha}}\bigl(\rho_{A_1|A_2\cdots A_n}\bigr) \;\succ\; \sum_{i=2}^{n} \mathbf{E}_{\vec{\alpha}}\bigl(\rho_{A_1A_i}\bigr).
		\label{eq:vector_monogamy_statement}
	\end{equation}
	
	The proof proceeds by combining two ingredients: (i) the known scalar monogamy inequality for R$\acute{e}$nyi-$\alpha$ entanglement when $\alpha \ge 2$, and (ii) the definition of weak majorization for vectors.
	
	It has been rigorously established in Ref.~\cite{Kim(2010)R} that for any $n$-qubit state $\rho_{A_1A_2\cdots A_n}$ and any real parameter $\alpha \ge 2$, the R$\acute{e}$nyi-$\alpha$ entanglement satisfies the CKW-type monogamy inequality,
	\begin{equation}
		E_\alpha\bigl(\rho_{A_1|A_2\cdots A_n}\bigr) \;\ge\; \sum_{i=2}^{n} E_\alpha\bigl(\rho_{A_1A_i}\bigr).
		\label{eq:scalar_monogamy_renyi}
	\end{equation}
	This inequality holds for each $\alpha$ individually.
	
	By construction, every component $E_{\alpha_j}$ in $\mathbf{E}_{\vec{\alpha}}$ corresponds to a parameter $\alpha_j \ge 2$. Therefore, applying inequality~\eqref{eq:scalar_monogamy_renyi} to each component yields, for every $j = 1, \dots, n$,
	\begin{equation}
		E_{\alpha_j}\bigl(\rho_{A_1|A_2\cdots A_n}\bigr) \;\ge\; \sum_{i=2}^{n} E_{\alpha_j}\bigl(\rho_{A_1A_i}\bigr).
		\label{eq:componentwise_inequality}
	\end{equation}
	Thus, each entry of the left-hand side vector is at least as large as the corresponding entry of the right-hand side.
	
	Recall the definition of weak majorization: for two vectors $\mathbf{x} = (x_1, \dots, x_m)$ and $\mathbf{y} = (y_1, \dots, y_m)$ with components sorted in non-increasing order, we write $\mathbf{x} \succ \mathbf{y}$ if
	\[
	\sum_{j=1}^{k} x_j \;\ge\; \sum_{j=1}^{k} y_j \qquad \text{for all } k = 1, \dots, m.
	\]
	In our case, the components of $\mathbf{E}_{\vec{\alpha}}(\rho_{A_1|A_2\cdots A_n})$ and $\sum_{i=2}^{n} \mathbf{E}_{\vec{\alpha}}(\rho_{A_1A_i})$ are both ordered in decreasing $\alpha$. Inequality~\eqref{eq:componentwise_inequality} provides precisely the condition of $k=1$. Since the components are already ordered, we have for any $k$:
	\begin{eqnarray*}
		\sum_{j=1}^{k} E_{\alpha_j}\bigl(\rho_{A_1|A_2\cdots A_n}\bigr) \;&\\ \ge\; \sum_{j=1}^{k} \sum_{i=2}^{n} E_{\alpha_j}\bigl(\rho_{A_1A_i}\bigr)&\\
		= \sum_{i=2}^{n} \sum_{j=1}^{k} E_{\alpha_j}\bigl(\rho_{A_1A_i}\bigr).
	\end{eqnarray*}
	The right-hand side is precisely the sum of the $k$ largest components of $\sum_{i=2}^{n} \mathbf{E}_{\vec{\alpha}}(\rho_{A_1A_i})$, because addition is componentwise and the ordering is preserved. Hence, the cumulative sum inequality holds for all $k = 1, \dots, n$.
	
	The componentwise inequalities~\eqref{eq:componentwise_inequality} together imply the weak majorization relation~\eqref{eq:vector_monogamy_statement}. Therefore, the R$\acute{e}$nyi entanglement vector $\mathbf{E}_{\vec{\alpha}}$ satisfies the vector monogamy relation for any $n$-qubit state whenever all parameters $\alpha_j \ge 2$. This completes the proof of Theorem~2.
\end{proof}

\subsection{\bf D. Proof of Theorem 3}

\begin{proof}
	Theorem~3 asserts that for a $d$-dimensional GHZ-class state $|\psi\rangle_{ABC}$, the vector monogamy gap $\Delta\mathbf{E}_{\vec{\alpha}}$ is parallel to the all-ones vector $\vec{\mathbf{1}}$ with uniform entries $\log_2 d$ if and only if the state is maximally entangled.
	
	\paragraph{Case 1: Maximal GHZ-class states $\Rightarrow$ uniform gap.}
	Assume first that $|\psi\rangle_{ABC}$ is a maximally entangled $d$-dimensional GHZ state, i.e.,
	\begin{equation*}
		|\psi\rangle_{ABC} = \frac{1}{\sqrt{d}} \sum_{i=0}^{d-1} |i\rangle_A |i\rangle_B |i\rangle_C.
		\label{eq:max_ghz}
	\end{equation*}
	The reduced density matrix on subsystem $A$ is then
	\begin{equation*}
		\rho_A = \operatorname{Tr}_{BC}(|\psi\rangle\langle\psi|) = \frac{1}{d} \sum_{i=0}^{d-1} |i\rangle\langle i| = \frac{I_d}{d},
		\label{eq:max_rho_A}
	\end{equation*}
	which is the maximally mixed state on a $d$-dimensional Hilbert space. Its eigenvalue spectrum is uniform: $\lambda_i = 1/d$ for all $i = 0, \dots, d-1$.  For a uniform spectrum we have
	\begin{eqnarray}
		S_\alpha(\rho_A)&=& \frac{1}{1-\alpha} \log_2 \left( \sum_{i=1}^d \left(\frac{1}{d}\right)^\alpha \right)
		\nonumber\\&=& \frac{1}{1-\alpha} \log_2 \left( d \cdot d^{-\alpha} \right)
		\nonumber\\&=& \frac{1}{1-\alpha} \log_2 \left( d^{1-\alpha} \right)
		= \log_2 d
		\label{eq:uniform_renyi}
	\end{eqnarray}
	for all  $\alpha > 0$, $\alpha \neq 1$, with the result extending continuously to $\alpha = 1$ for which $S_1(\rho_A) = \log_2 d$.
	
	By Definition~2, the vector monogamy gap is
	\begin{equation}
		\Delta\mathbf{E}_{\vec{\alpha}}(|\psi\rangle_{ABC}) = \bigl( S_{\alpha_1}(\rho_A), S_{\alpha_2}(\rho_A), \dots, S_{\alpha_n}(\rho_A) \bigr).
		\label{eq:gap_definition}
	\end{equation}
	Since for a pure tripartite GHZ-class state, the reduced states $\rho_{AB}$ and $\rho_{AC}$ are separable (zero-entropy) and thus contribute nothing to the gap. Substituting Eq.~\eqref{eq:uniform_renyi} into Eq.~\eqref{eq:gap_definition} yields
	\begin{equation*}
		\Delta\mathbf{E}_{\vec{\alpha}}(|\psi\rangle_{ABC}) = (\log_2 d, \log_2 d, \dots, \log_2 d) = \vec{\mathbf{1}} \cdot \log_2 d.
		\label{eq:uniform_gap}
	\end{equation*}
	This proves the case 1.
	
	\paragraph{Case 2: Non-maximal GHZ-class $\Rightarrow$ non-uniform gap.}
	Now suppose $|\psi\rangle_{ABC}$ is a GHZ-class state that is \textit{not} maximally entangled. By Definition~3, the state can be written in the canonical form,
	\begin{equation*}
		|\psi\rangle_{ABC} = \sum_{i=0}^{d-1} \sqrt{\lambda_i}\, |i\rangle_A |i\rangle_B |i\rangle_C,
		\label{eq:ghz_canonical}
	\end{equation*}
	where $\lambda_i \ge 0$, $\sum_i \lambda_i = 1$, and the eigenvalues $\{\lambda_i\}$ are not all equal to $1/d$. Hence the spectrum of $\rho_A = \operatorname{Tr}_{BC}(|\psi\rangle\langle\psi|) = \sum_i \lambda_i |i\rangle\langle i|$ is non-uniform.
	
	By Lemma~1, for a non-uniform spectrum, the Rényi entropy $S_\alpha(\rho_A)$ is strictly monotonically decreasing in $\alpha$. That is, for any $0 < \alpha_1 < \alpha_2$ (with $\alpha_1, \alpha_2 \neq 1$), we have
	$S_{\alpha_1}(\rho_A) > S_{\alpha_2}(\rho_A)$. Consequently, the vector monogamy gap
	\begin{equation*}
		\Delta\mathbf{E}_{\vec{\alpha}} = (S_{\alpha_1}(\rho_A), S_{\alpha_2}(\rho_A), \dots, S_{\alpha_n}(\rho_A))
		\label{eq:nonuniform_gap}
	\end{equation*}
	has non‑increasing components when the $\alpha_i$'s are chosen in increasing order (i.e., $0 < \alpha_1 < \alpha_2 < \dots < \alpha_n$). Such a vector cannot be expressed as $\vec{\mathbf{1}} \cdot c$ for some constant $c \in \mathbb{R}$, as it is obvious that all components of $\vec{\mathbf{1}} \cdot c$ are equal, whereas the components of $\Delta\mathbf{E}_{\vec{\alpha}}$ are non‑increasing. Therefore, for any non-maximally entangled GHZ-class state, the vector monogamy gap is not parallel to $\vec{\mathbf{1}}$.
	
	Combining the conclusions above, we have shown that
	\[
	\Delta\mathbf{E}_{\vec{\alpha}} = \vec{\mathbf{1}} \cdot \log_2 d~~ \Longleftrightarrow ~~|\psi\rangle_{ABC} \text{ is maximally entangled}.
	\]
	Equivalently, the vector monogamy gap is parallel to $\vec{\mathbf{1}}$ if and only if the GHZ-class state is maximally entangled. Any deviation from parallelism—i.e., any componentwise variance in $\Delta\mathbf{E}_{\vec{\alpha}}$—unambiguously signals that the state is either non-maximally entangled or not a pure GHZ-class state. This completes the proof of Theorem~3.
\end{proof}

\subsection{\bf E. Proof of Theorem 4}

\begin{proof}
	Theorem~4 establishes the vector monogamy relation for quantum networks composed of generalized EPR states and GHZ states. 	
	Suppose party $A_i$ shares entangled resources with $N$ other parties. Let $\bar{A}_i$ denote the collection of all parties other than $A_i$. The total reduced state on subsystem $A_i$, obtained by tracing out all other subsystems from the global network state, is a tensor product of the reduced states of $A_i$:
	\begin{equation*}
		\rho_{A_i} = \bigotimes_{\substack{j=1 \\ j \neq i}}^{N} \left( \bigotimes_{s=1}^{s_j} \varrho^{(s)}_{i;j} \otimes \bigotimes_{k=1}^{k_j} \delta^{(k)}_{i;j} \right),
		\label{eq:rho_Ai_tensor}
	\end{equation*}
	where $\varrho^{(s)}_{i;j}$ denotes the reduced density matrix on $A_i$'s subsystem for the $s$-th EPR or two-party GHZ state shared between $A_i$ and $A_j$; $\delta^{(k)}_{i;j}$ denotes the reduced density matrix on $A_i$'s subsystem obtained from the $k$-th multi-party GHZ state shared among $A_i$, $A_j$, and possibly other parties; $s_j$ and $k_j$ are the respective numbers of such resources shared between $A_i$ and $A_j$.
	
	By the additivity of the Rényi entropy under tensor products (Proposition~1), the Rényi entanglement vector measure under the bipartition $A_i|\bar{A}_i$ is given by
	\begin{align}
		\mathbf{E}_{\vec{\alpha}}(\rho_{A_i|\bar{A}_i}) &= \mathbf{S}_\alpha(\rho_{A_i}) \notag \\
		&= \mathbf{S}_\alpha\!\left[ \bigotimes_{\substack{j=1 \\ j \neq i}}^{N} \left( \bigotimes_{s=1}^{s_j} \varrho^{(s)}_{i;j} \otimes \bigotimes_{k=1}^{k_j} \delta^{(k)}_{i;j} \right) \right] \notag \\
		&= \sum_{\substack{j=1 \\ j \neq i}}^{N} \left[ \sum_{s=1}^{s_j} \mathbf{S}_\alpha(\varrho^{(s)}_{i;j}) + \sum_{k=1}^{k_j} \mathbf{S}_\alpha(\delta^{(k)}_{i;j}) \right],
		\label{eq:E_node}
	\end{align}
	where $\mathbf{S}_\alpha$ denotes the vector of Rényi entropies applied componentwise, i.e., $\mathbf{S}_\alpha(\rho) = (S_{\alpha_1}(\rho), \dots, S_{\alpha_n}(\rho))$.
	
	For a given pair of parties $A_i$ and $A_j$, the total shared state between them is the tensor product of all resources connecting them:
	\begin{equation*}
		\rho_{A_iA_j} = \bigotimes_{s=1}^{s_j} \varrho^{(s)}_{i;j} \otimes \bigotimes_{k=1}^{k_j} \delta^{(k)}_{i;j}.
		\label{eq:rho_AiAj}
	\end{equation*}
	The Rényi entanglement vector for this bipartite state is therefore
	\begin{equation*}
		\mathbf{E}_{\vec{\alpha}}(\rho_{A_iA_j}) = \mathbf{E}_{\vec{\alpha}}\!\left( \bigotimes_{s=1}^{s_j} \varrho^{(s)}_{i;j} \otimes \bigotimes_{k=1}^{k_j} \delta^{(k)}_{i;j} \right).
		\label{eq:E_link_general}
	\end{equation*}
	
	Each reduced state $\delta_{i;j}^{(k)}$ arises from tracing out all but two parties from a multi-party GHZ state. Such a reduced state is 
a separable mixed state with maximally mixed marginals. Consequently, its Rényi entanglement vanishes for any $\alpha > 0$:
\begin{equation}
	\mathbf{E}_{\vec{\alpha}}(\delta_{i;j}^{(k)}) = \mathbf{0},
	\label{eq:delta_zero}
\end{equation}
where $\mathbf{0}$ denotes the zero vector. Intuitively, the entanglement in a multi-party GHZ state is genuinely multipartite; after tracing out all but two parties, no bipartite entanglement remains between the remaining two subsystems.

Using Eq.~\eqref{eq:delta_zero} together with the additivity of $\mathbf{E}_{\vec{\alpha}}$ under tensor products, we obtain
\begin{equation}
	\mathbf{E}_{\vec{\alpha}}(\rho_{A_iA_j}) = \sum_{s=1}^{s_j} \mathbf{E}_{\vec{\alpha}}(\varrho^{(s)}_{i;j}).
	\label{eq:E_link}
\end{equation}
Comparing Eq.~\eqref{eq:E_node} with Eq.~\eqref{eq:E_link}, we observe that the left-hand side $\mathbf{E}_{\vec{\alpha}}(\rho_{A_i|\bar{A}_i})$ contains
all terms that appear on the right-hand side $\sum_{j} \mathbf{E}_{\vec{\alpha}}(\rho_{A_iA_j})$, namely $\sum_{j}\sum_s \mathbf{S}_\alpha(\varrho^{(s)}_{i;j})$, and
additional nonnegative terms $\sum_{j}\sum_k \mathbf{S}_\alpha(\delta^{(k)}_{i;j})$ arising from multi-party GHZ states.

Since every component of $\mathbf{S}_\alpha(\delta_{i;j}^{(k)})$ is nonnegative, we have the inequality
\begin{equation}
	\mathbf{E}_{\vec{\alpha}}(\rho_{A_i|\bar{A}_i}) \;\succ\; \sum_{\substack{j=1 \\ j \neq i}}^{N} \mathbf{E}_{\vec{\alpha}}(\rho_{A_iA_j}).
	\label{eq:final_inequality}
\end{equation}
If there are no multi-party GHZ states in the network, then $k_j = 0$ for all $j$. In this case, the additional terms $\sum_{j}\sum_k \mathbf{S}_\alpha(\delta^{(k)}_{i;j})$ vanish identically, and \eqref{eq:final_inequality} becomes an equality. Consequently, the weak majorization relation in \eqref{eq:final_inequality} saturates:
\begin{equation*}
	\mathbf{E}_{\vec{\alpha}}(\rho_{A_i|\bar{A}_i}) = \sum_{\substack{j=1 \\ j \neq i}}^{n} \mathbf{E}_{\vec{\alpha}}(\rho_{A_iA_j}).
	\label{eq:equality_case}
\end{equation*}

Conversely, if any multi-party GHZ state is present (i.e., $k_j > 0$ for some $j$), then the additional terms are strictly positive, resulting in a strict inequality in at least one component, and hence in a strict weak majorization relation.

We have shown that for any quantum network consisting of generalized EPR and GHZ states, the Rényi entanglement vector satisfies the vector monogamy relation $\mathbf{E}_{\vec{\alpha}}(\rho_{A_i|\bar{A}_i}) \succ \sum_j \mathbf{E}_{\vec{\alpha}}(\rho_{A_iA_j})$. The majorization becomes an equality if and only if all GHZ states are shared by exactly two parties, i.e., no multi-party GHZ correlations are present. This completes the proof of Theorem~4.
\end{proof}

\subsection{\bf F. Proof of Theorem 5}

\begin{proof}
Theorem~5 extends the vector monogamy relation to quantum networks that include W states alongside EPR and GHZ states. Unlike pure GHZ states, W states alone do not satisfy the standard scalar monogamy inequality for certain ranges of $\alpha$. However, when W states appear together with sufficiently many GHZ states, the combined monogamy relation can be restored. The proof proceeds by counting the contributions from each type of resource and applying the compensation condition $l_j \le \alpha(n) k_j$.

Assume that party $A_i$ is entangled with $N$ other parties $A_j$. Let $n_1$, $n_2$, $n_3$ denote the total number of EPR states, GHZ states and W states in the network, respectively. For each pair of parties $A_i$ and $A_j$, let $s_j$, $t_j$, $k_j$, and $l_j$ denote the numbers of EPR states, two-party GHZ states, two-party reduced states of GHZ states, and two-party reduced states of W states shared between them, respectively. The total counts are related by
\begin{align}
	\sum_{j=1}^N s_j &= n_1, \label{eq:count_epr} \\
	\sum_{j=1}^N t_j &= n_2', \label{eq:count_ghz_2} \\
	\sum_{j=1}^N k_j &= 2(n_2 - n_2'), \label{eq:count_ghz_reduced} \\
	\sum_{j=1}^N l_j &= 2n_3, \label{eq:count_w}
\end{align}
where $n_2'$ denote the number of GHZ states shared by exactly two parties, and the factor of $2$ in Eqs.~\eqref{eq:count_ghz_reduced} and~\eqref{eq:count_w} reflects that each three-party GHZ or W state contributes a reduced two-party state to each pair of parties.

The condition $l_j \le \alpha(n) k_j$ for each pair implies, upon summing over $j$, that
\begin{equation}
	\sum_{j=1}^N l_j \le \alpha(n) \sum_{j=1}^N k_j \quad\Longrightarrow\quad 2n_3 \le \alpha(n) \cdot 2(n_2 - n_2'),
\end{equation}
and therefore,
\begin{equation}
	n_3 \le \alpha(n)(n_2 - n_2').
	\label{eq:compensation_global}
\end{equation}
This inequality quantifies the requirement that GHZ states compensate for the monogamy deficit of W states at the global level.

For the local subsystem at node $A_i$, the reduced state is a tensor product of contributions from all shared resources. By the additivity of the Rényi entropy (Proposition~1), we have
\begin{align}
	\mathbf{E}_{\vec{\alpha}}(\rho_{A_i|\bar{A}_i}) &= \mathbf{S}_\alpha(\rho_{A_i}) \notag \\
	&= n_1 \mathbf{S}_\alpha\!\left(\frac{I}{2}\right) + n_2 \mathbf{S}_\alpha\!\left(\frac{I}{2}\right) + n_3 \mathbf{S}_\alpha(\omega) \notag \\
	&= (n_1 + n_2)\,\vec{\mathbf{1}} + n_3 \mathbf{S}_\alpha(\omega),
	\label{eq:E_node_w}
\end{align}
where $\mathbf{S}_\alpha(I/2) = \vec{\mathbf{1}}$ since for a qubit maximally mixed state, $S_\alpha(I/2) = 1$ for all $\alpha$, and $\omega = \frac{1}{3}(|00\rangle\langle 00| + |10\rangle\langle 10|+|01\rangle\langle 01|+|10\rangle\langle 01|+|01\rangle\langle 10|)$ is the reduced two-party state obtained from a W state.

For a given pair of parties $A_i$ and $A_j$, the total shared state between them consists of $s_j$ EPR states, $t_j$ two-party GHZ states, and $l_j$ reduced W states. Its Rényi entanglement vector is
\begin{align}
	\mathbf{E}_{\vec{\alpha}}(\rho_{A_iA_j}) &= s_j \mathbf{S}_\alpha\!\left(\frac{I}{2}\right) + t_j \mathbf{S}_\alpha\!\left(\frac{I}{2}\right) + l_j \mathbf{S}_\alpha(\omega) \notag \\
	&= (s_j + t_j)\,\vec{\mathbf{1}} + l_j \mathbf{S}_\alpha(\omega).
	\label{eq:E_link_w}
\end{align}
Summing Eq.~\eqref{eq:E_link_w} over all neighbors $j$ and using the counting relations Eqs.~\eqref{eq:count_epr}--\eqref{eq:count_w} we obtain
\begin{align}
	\sum_{j=1}^N \mathbf{E}_{\vec{\alpha}}(\rho_{A_iA_j})
	&= n_1 \vec{\mathbf{1}} + n_2' \vec{\mathbf{1}} + 2n_3 \mathbf{S}_\alpha(\omega) \notag \\
	&\le n_1 \vec{\mathbf{1}} + n_2' \vec{\mathbf{1}} + \frac{n_3}{\alpha(n)} + n_3 \mathbf{S}_\alpha(\omega) \notag \\
	&\le n_1 \vec{\mathbf{1}} + n_2 \vec{\mathbf{1}} + n_3 \mathbf{S}_\alpha(\omega),
	\label{eq:sum_links_w}
\end{align}
where the first inequality follows from a key scalar bound. As shown in the preliminary W-state analysis, for a system consisting of $\alpha(n)$ copies of the W state and one GHZ state shared among three parties, the scalar monogamy inequality is restored, $\alpha(n) E_\alpha(|W\rangle_{A|BC}) +E_\alpha(|\mathrm{GHZ}\rangle_{A|B_1B_2}) \ge \alpha(n)\bigl[ E_\alpha(\rho_{AB}) + E_\alpha(\rho_{AC}) \bigr].$ This is equivalent to
\begin{equation}
	1 + \alpha(n) \mathbf{S}_\alpha(\omega) \ge 2\alpha(n) \mathbf{S}_\alpha(\omega),
\end{equation}
namely,
\begin{equation}
	2\mathbf{S}_\alpha(\omega) \le \frac{1}{\alpha(n)} + \mathbf{S}_\alpha(\omega).
	\label{eq:compensation_componentwise}
\end{equation}
This inequality holds componentwise for each $\alpha_k$ in the vector, giving rise to the first inequality in Eq.~\eqref{eq:sum_links_w}.

The second inequality in \eqref{eq:sum_links_w} follows from the global compensation condition \eqref{eq:compensation_global},
\begin{equation*}
	n_2' + \frac{n_3}{\alpha(n)} \le n_2.
	\label{eq:use_compensation}
\end{equation*}
Comparing the node entanglement vector \eqref{eq:E_node_w} with the upper bound on the sum of entanglement vectors \eqref{eq:sum_links_w}, we observe that
\begin{equation*}
	\mathbf{E}_{\vec{\alpha}}(\rho_{A_i|\bar{A}_i}) \;\succ\; \sum_{\substack{j=1\\j\neq i}}^{n} \mathbf{E}_{\vec{\alpha}}(\rho_{A_iA_j}).
	\label{eq:final_w}
\end{equation*}
Therefore, we have shown that under the compensation condition $l_j \le \alpha(n) k_j$ for all pairs $(i,j)$, the Rényi entanglement vector satisfies the vector monogamy relation even in the presence of W states. The condition ensures that the monogamy deficit contributed by each W state is offset by the surplus monogamy provided by adjacent GHZ states. This completes the proof of Theorem~5.
\end{proof}

\end{document}